# Discovery of novel Ni-Based Layered Structure and its Derivatives

Xu Chen(陈旭)[1], Jian-gang Guo（郭建刚）[1], Tianping Ying(应天平)[1*]

*[1]Beijing National Laboratory for Condensed Matter Physics, Institute of Physics, Chinese Academy of Sciences, Beijing 100190, China*

**Abstract:** The recent discovery of superconductivity in $La_3Ni_2O_7$ under pressure, with a transition temperature $T_c$ of approximately 80 K, has ignited a renewed interest in exploring novel Ni-based layered structures. Here, by introducing Sb substitution into a known superconducting family $La_2O_2(Ni_{1-x}Cu_x)_5Sb_3$, we have uncovered $La_2O_2Ni_5Sb_3$ (Immm) with an orthorhombic distortion persisting up to 825 K and an inferred orthorhombic-to-tetragonal transition possibly above this temperature. Through Cu substitution at the Ni site in $La_2O_2(Ni_{1-x}Cu_x)_5Sb_3$, we successfully synthesized two novel compounds: $LaONi_{2-\delta}Cu_2Sb_2$ (P4/nmm) and $LaOCu_{2-\delta}Sb$ (Cmma). We have detailed the structural evolution with doping and temperature in the above three phases and conducted preliminary measurements of their ambient pressure properties. Further investigations, particularly regarding their high-pressure response, are highly anticipated to unveil unprecedented phenomena in these newly discovered layered structures.

* To whom correspondence should be addressed: ying@iphy.ac.cn

# Introduction

After more than three decades of intensive research on cuprate superconductors, several shared characteristics have been identified as potentially relevant to their remarkably high superconducting transition temperatures ($T_c$)[1,2,3]. A prominent empirical guideline is the association of high $T_c$ with Cu in a nominal $3d^{9-\delta}$ electronic configuration, as exemplified by $YBa_2Cu_3O_{7-\delta}$ ($T_c$ =93 K)[4,5] and $(La,Sr)_2CuO_4$ ($T_c$ =38 K)[6,7]. Within a simplified single-orbital picture, the $3d^{9-\delta}$ configuration leaves the $d_{x^2-y^2}$ orbital partially occupied, so that this orbital plays a central role in the low-energy electronic structure and motivates single-band descriptions[8,9,10]. Inspired by these observations, structurally related nickelates have long been investigated as candidate superconductors. This prospect was realized with the discovery of superconductivity in an infinite-layer $(Nd,Sr)NiO_2$ thin film[11]. This breakthrough was achieved by employing soft chemical reduction to remove apical oxygen from the parent $(Nd,Sr)NiO_3$[12,13]. Electron-counting analysis of $(Nd,Sr)NiO_2$ yields a nominal Ni electronic configuration of $3d^{9-\delta}$, similar to the electronic configuration commonly associated with cuprates, thereby stimulating renewed interest in Ni-based superconductivity[14,15,16].

More recently, the discovery of superconductivity in pressurized $La_3Ni_2O_7$, with a critical temperature exceeding the boiling point of liquid nitrogen, has attracted considerable attention[17,18,19,20,21,22,23,24]. Notably, $La_3Ni_2O_7$ has an average formal Ni valence of approximately +2.5, corresponding to a nominal $3d^{7.5}$ electronic configuration, in contrast to the nominal $Ni^+$ state in undoped infinite-layer $LaNiO_2$. Moreover, $La_3Ni_2O_7$ exhibits a multiband electronic structure involving multiple Ni $3d$ orbitals, which differs from the single-orbital picture often invoked for cuprate-analogous infinite-layer systems[25,26,27]. These differences demonstrate that the nominal Ni valence alone does not define a common electronic regime and that a numerically intermediate valence does not necessarily represent physically intermediate behavior. Taken together, these studies motivate the exploration of nickel-based layered materials not only through electron counting, but also through control of their crystal structures, local coordination geometries, and the connectivity of their conducting blocks. The design and synthesis of such compounds therefore provide a materials basis for investigating how chemical substitution modifies their layered structural units and for subsequently examining the associated changes in physical properties.

In this paper, we focus on the chemical tailoring of layered structural units and report the structural evolution and physical properties of the $La_2O_2(Ni_{1-x}Cu_x)_5Sb_3$ family. Specifically, we replace As at the pnictogen site with larger Sb atoms to examine how pnictogen substitution affects the lattice parameters, local bonding environments, and structural transition of the Ni-based conducting blocks. Furthermore, we systematically substitute Cu at the Ni sites to investigate the structural stability and evolution of the [Ni/Cu-Sb] building blocks. This approach leads to the discovery of three novel layered compounds: $La_2O_2Ni_5Sb_3$ (Immm), $LaONi_{2-\delta}Cu_2Sb_2$ (P4/nmm), and $LaOCu_{2-\delta}Sb$ (Cmma). We detail their crystal structures, temperature-dependent structural evolution, and basic transport and magnetic properties at ambient pressure. This study expands the family of Ni-based layered materials and establishes a direct connection between chemical substitution, the reorganization of layered structural units, and the resulting structural evolution. Their electronic properties and responses to external variables such as pressure remain subjects for future investigation.

# Experimental Methods

## Sample preparation

A series of polycrystalline samples of $La_2O_2Ni_5(As_{1-x}Sb_x)_3$, $La_2O_2(Ni_{1-x}Cu_x)_5Sb_3$, $LaONi_{2-\delta}Cu_2Sb_2$, and $LaOCu_{2-\delta}Sb$ were synthesized using solid-state reaction method. The binary precursors LaAs/Sb, $Cu_3As/Sb$, and NiAs/Sb were pre-synthesized by reacting La filings, Cu, Ni, and As powders at 1000 K for 20 h. Then, the powders of LaAs/Sb, $Cu_3As/Sb$, NiAs/Sb, $La_2O_3$, Ni, and Cu were weighed according to the stoichiometric ratios, ground, and pelleted under 50 MPa in an argon-filled glove box. The pellets were loaded into an $Al_2O_3$ crucible and sealed in evacuated silica tubes, heated at 1000 K for 20 h, and subsequently sintered at 1250 K for 40 h.

## Characterization

The as-prepared samples were characterized by powder X-ray diffraction (PXRD) at room temperature using a PANalytical X’Pert diffractometer (Cu Kα radiation) equipped with low- and high-temperature options operating over 10–300 K and 300–825 K, respectively. Rietveld refinements of the data were performed using the Fullprof package. The composition of the sample was determined by Energy Dispersive Spectroscopy (EDS). Low-temperature electron-diffraction measurements were performed using an ARM-200F (JEOL, Tokyo, Japan) scanning transmission electron microscope (STEM) operated at 200 kV, equipped with a side-entry liquid-He stage and a CEOS Cs corrector (CEOS GmbH, Heidelberg, Germany). X-ray photoelectron spectroscopy (XPS) measurements were performed using a JEOL JPS9200 analyzer. The electrical resistivity ($\rho$) was measured through the standard four-wire method on the physical property measurement system (PPMS, Quantum Design). The dc magnetic susceptibility ($\chi$) was characterized using a vibrating sample magnetometer (VSM, Quantum Design).

# Results and Discussion

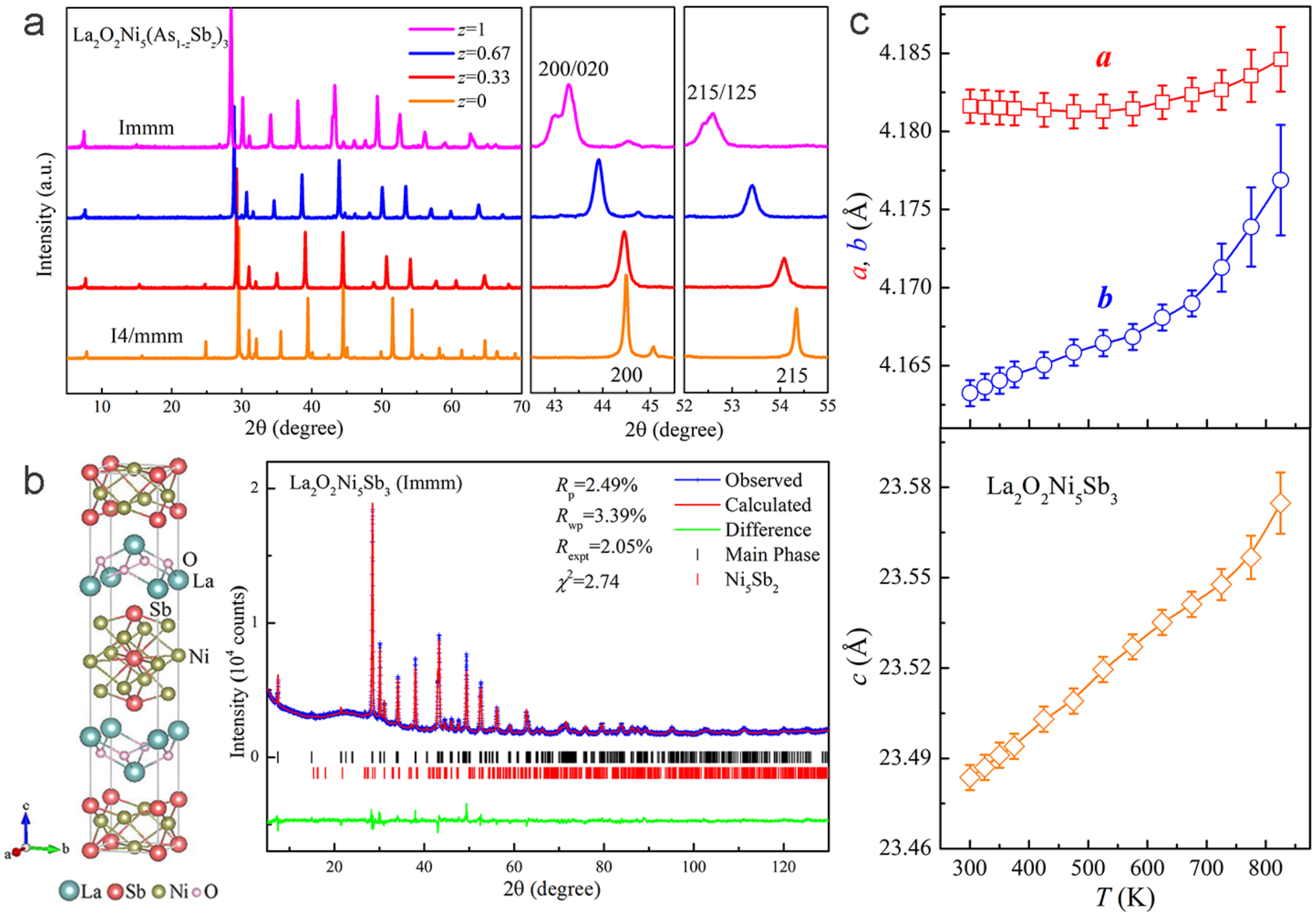

**Fig. 1.** (a) The powder x-ray diffraction (PXRD) patterns of a series of $La_2O_2Ni_5(As_{1-x}Sb_x)_3$ samples. The two right-hand panels show the shifts and splitting of the (200) and (215) peaks. (b) Crystal structure and Rietveld refinement of PXRD of $La_2O_2Ni_5Sb_3$. The gray, red, yellow, and pink colors represent the La, Sb, Ni, and O atoms, respectively. (c) Temperature-dependent crystallographic parameters of $La_2O_2Ni_5Sb_3$ from 300-825 K.

We prepared a series of $La_2O_2Ni_5(As_{1-x}Sb_x)_3$ ($x$=0, 0.33, 0.67, 1) samples spanning the composition range of the solid solution to investigate the structure variation. The PXRD patterns of $La_2O_2Ni_5(As_{1-x}Sb_x)_3$ were collected at room temperature, as shown in Fig. 1a. All the diffraction peaks systematically shift to lower angles with increasing Sb content, indicating that the As atoms are successfully substituted by Sb atoms with a larger ionic radius. Based on the initial model $La_2O_2Ni_5As_3$, the crystal structure of $La_2O_2Ni_5(As_{1-x}Sb_x)_3$ ($x$=0.33, 0.67) can be indexed by a body-centered tetragonal cell with space group I4/mmm (No. 139), which consists of a fluorite-type $RE_2O_2$ layer and a $Ni_5(As_{1-x}Sb_x)_3$ block. Meanwhile, the lattice parameters $a$ and $c$, together with the unit-cell volume $V$, increase monotonically, as shown in

Fig. S1. At $x=1$, we observe that only diffraction peaks with inequivalent $a$ and $b$ axes, such as the (200) and (215) peaks, undergo obvious splitting into pairs of (200)/(020) and (215)/(125) peaks, respectively. In contrast, all other peaks show no splitting at all. This phenomenon is a typical signature of symmetry breaking induced by the structural transition from the tetragonal phase (C4, I4/mmm, No. 139) to the orthorhombic phase (C2, Immm, No. 71).

Figure 1b exhibits the Rietveld refinements of the PXRD pattern of $La_2O_2Ni_5Sb_3$ collected at room temperature. Based on the low-temperature orthorhombic structural model of $La_2O_2Ni_5As_3$ below 260 K and the EDS results in Fig. S2, we constructed the initial model by setting La(1) (0, 0, 0.3006), Ni(1) (0.5, 0.5, 0), Ni(2) (0.5, 0, 0.0904), Ni(3) (0, 0.5, 0.0668), Sb(1) (0, 0, 0.1186), Sb(2) (0, 0, 0), and O(1) (0.5, 0, 0.2542) as per block, which are summarized in Table S1. The refined lattice constants are $a$=4.1979 (1) Å, $b$=4.1688 (2) Å, $c$=23.5516 (9) Å, and $V$=412.16 (3) Å3. The Rietveld refinement successfully converges to $R_{\mathrm{p}}$=2.49 %, $R_{\mathrm{wp}}$=3.39 %, $R_{\mathrm{expt}}$=2.05 %, and $\chi^2$=2.74, indicating the reliable structural determination.

As shown in the Temperature-dependent XRD patterns in Fig. S3, the separation between the (200) and (020) peaks near $2\theta$=43.3°, which are characteristic of the orthorhombic phase, gradually decreases with increasing temperature. In particular, upon heating to 825 K, the maximum temperature accessible in our XRD measurements, the two peaks almost merge into a single peak, indicating a tendency toward an orthorhombic-to-tetragonal structural transformation. Furthermore, we performed preliminary indexing of all the XRD patterns and extracted the lattice parameters $a$, $b$, and $c$ in Fig. 1c. At room temperature, $a$=4.182 Å and $b$=4.163 Å, giving a difference of 0.019 Å. As the temperature increases to 575 K, the two lattice parameters gradually approach each other. Upon further heating, $b$ increases rapidly and approaches $a$. At 825 K, $a$ and $b$ reach 4.185 and 4.177 Å, respectively, with their difference reduced to 0.008 Å. This difference is approximately 60% smaller than that at room temperature. Based on this increasingly rapid convergence, we infer that $a$ and $b$ would likely become nearly equal at higher temperatures. Previous literature has reported that the structural transition temperature $T_{\mathrm{s}}$ for the $La_2O_2Ni_5As_3$, corresponding to the C4 to C2 transition, is 260

K[28,29]. Accordingly, we deduce that the orthorhombic-to-tetragonal structural transition temperature of $La_2O_2Ni_5Sb_3$ is inferred to lie above 825 K.

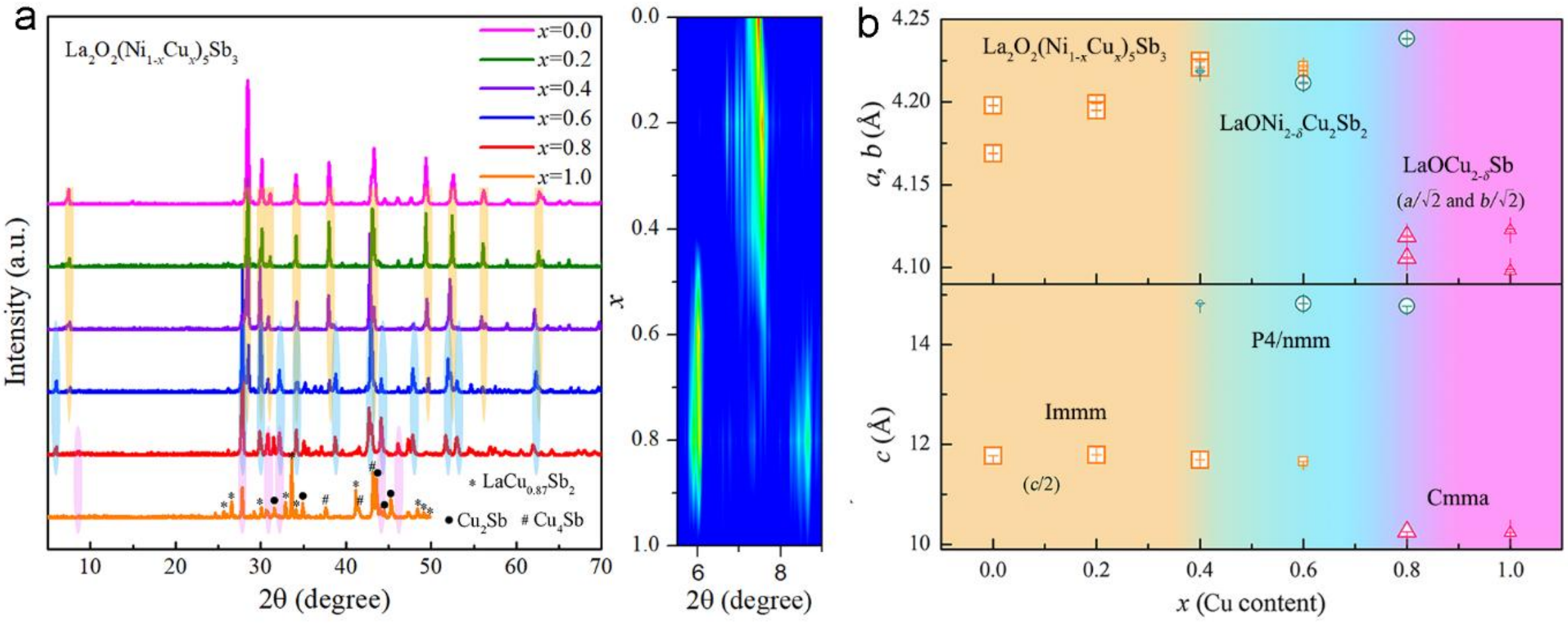

**Fig. 2.** (a) The powder x-ray patterns of $La_2O_2(Ni_{1-x}Cu_x)_5Sb_3$. For x>0.4, the $La_2O_2(Ni_{1-x}Cu_x)_5Sb_3$ phase disappear and change into $LaONi_{2-\delta}Cu_2Sb_2$, and $LaOCu_{2-\delta}Sb$. At $x=1.0$, both new phases disappear and ternary and binary phases of $LaCu_{0.87}Sb_2$, $Cu_2Sb$, and $Cu_4Sb$ finally remain. The right panel shows the color contour in the range of 5.5−9°. (b) Reduced lattice parameters of $La_2O_2(Ni_{1-x}Cu_x)_5Sb_3$, $LaONi_{2-\delta}Cu_2Sb_2$, and $LaOCu_{2-\delta}Sb$ as a function of nominal Cu content $x$. The size of each data point indicates the relative phase fraction, with larger points corresponding to higher phase fractions. The yellow, blue, and purple regions indicate areas dominated by $La_2O_2(Ni_{1-x}Cu_x)_5Sb_3$, $LaONi_{2-\delta}Cu_2Sb_2$ and $LaOCu_{2-\delta}Sb$, respectively.

To explore the evolution of structure against Cu substitution, we prepared a series of Cu-doped $La_2O_2Ni_5Sb_3$ samples, with their respective PXRD patterns displayed in Fig. 2a. The lattice parameters obtained by indexing the corresponding diffraction patterns are shown in Fig. 2b. For $x<0.4$, the lattice parameters $a$ and $b$ increase slightly and gradually converge with increasing Cu content, suggesting a tendency for the orthorhombic phase to evolve toward a tetragonal phase. In contrast, $c$ remains nearly unchanged with increasing Cu content. Above $x=0.4$, the $La_2O_2(Ni_{1-x}Cu_x)_5Sb_3$ phase gradually diminishes, accompanied by the formation of two additional layered phases, $LaONi_{2-\delta}Cu_2Sb_2$, and $LaOCu_{2-\delta}Sb$. The right panel of Fig. 2a shows the X-ray signature peak (00l) with periodicity along the crystallographic $c$ axis, allowing the phase separation of $La_2O_2(Ni_{1-x}Cu_x)_5Sb_3$ into two new phases with distinctly different $c$ values for $x>0.4$ to be visualized more intuitively. The lattice parameters obtained by further indexing are shown in Fig. 2b. For $x>0.4$, the diffraction patterns of the two new phases, $LaONi_{2-\delta}Cu_2Sb_2$ and $LaOCu_{2-\delta}Sb$, can be indexed using the P4/nmm and Cmma space groups, respectively. To facilitate comparison, the $c$ parameter of $La_2O_2(Ni_{1-x}Cu_x)_5Sb_3$ was divided by 2, while the $a$ and $b$ parameters of $LaOCu_{2-\delta}Sb$ were divided by $\sqrt{2}$ in the figure to obtain reduced lattice parameters. After this normalization, it becomes evident that, for $x>0.4$, $La_2O_2(Ni_{1-x}Cu_x)_5Sb_3$ separates into $LaONi_{2-\delta}Cu_2Sb_2$, which has larger $a$ and $c$ parameters, and $LaOCu_{2-\delta}Sb$, which has smaller $a$, $b$, and $c$ parameters. At $x=1$, these two new phases are ultimately replaced by a mixture comprising the ternary phase $LaCu_{0.87}Sb_2$ and the binary phases $Cu_2Sb$ and $Cu_4Sb$. Collectively, these results clearly reveal the overall structural evolution of the $La_2O_2(Ni_{1-x}Cu_x)_5Sb_3$ system.

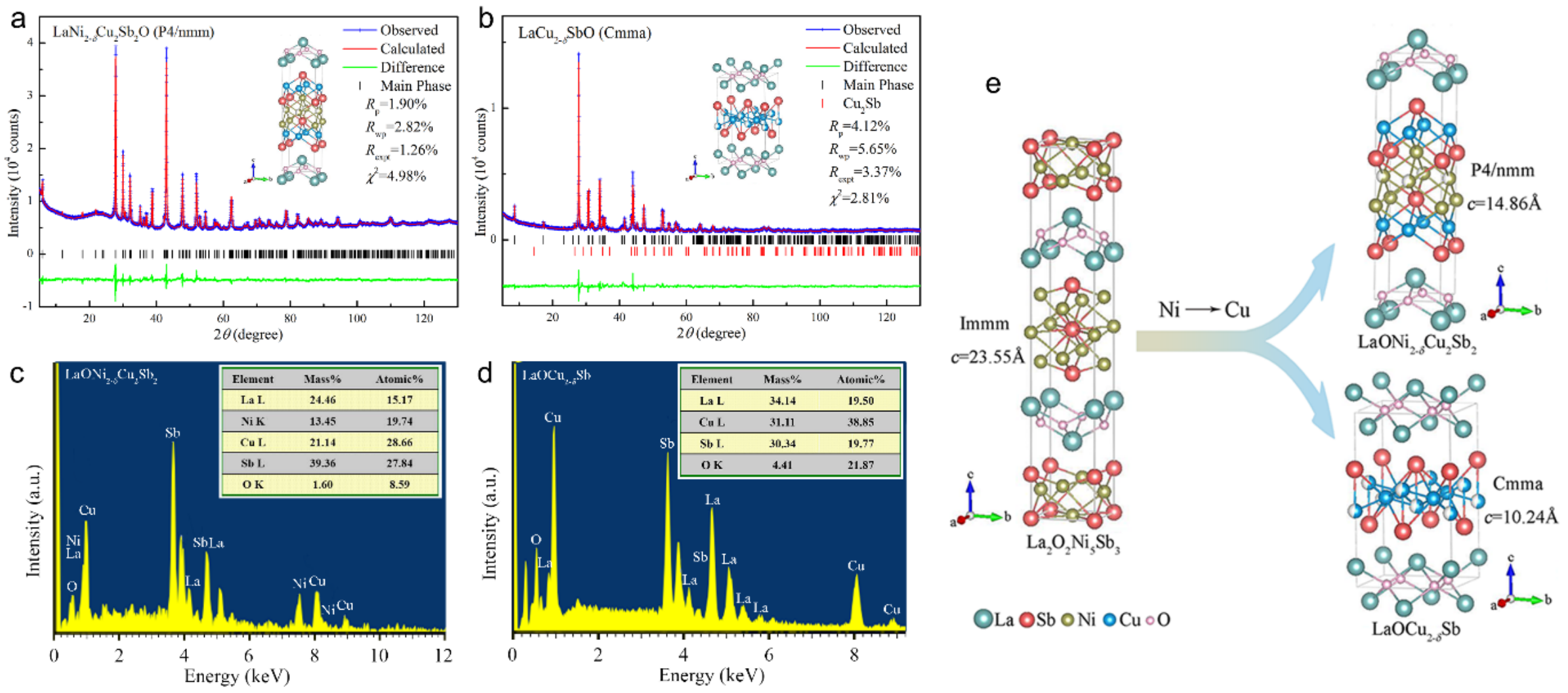

| Element | Mass% | Atomic% |
| --- | --- | --- |
| La L | 24.46 | 15.17 |
| Ni K | 13.45 | 19.74 |
| Cu L | 21.14 | 28.66 |
| Sb L | 39.36 | 27.84 |
| O K | 1.60 | 8.59 |

| Element | Mass% | Atomic% |
| --- | --- | --- |
| La L | 34.14 | 19.50 |
| Cu L | 31.11 | 38.85 |
| Sb L | 30.34 | 19.77 |
| O K | 4.41 | 21.87 |

**Fig. 3.** Rietveld refinements of powder X-ray pattern of $LaONi_{2-\delta}Cu_2Sb_2$ (a) and $LaOCu_{2-\delta}Sb$ (b) collected at room temperature. The insets are crystal structures of $LaONi_{2-\delta}Cu_2Sb_2$ and $LaOCu_{2-\delta}Sb$, respectively. Energy dispersive spectroscopy (EDS) of $LaONi_{2-\delta}Cu_2Sb_2$ (c) and $LaOCu_{2-\delta}Sb$ (d), respectively. (e) Structural evolution from the $La_2O_2Ni_5Sb_3$ phase to $LaONi_{2-\delta}Cu_2Sb_2$, and $LaOCu_{2-\delta}Sb$ phases with doping Cu. The gray, red, yellow, blue, and pink colors represent the La, Sb, Ni, Cu, and O atoms, respectively.

Furthermore, we independently synthesize the pure phases of $LaONi_{2-\delta}Cu_2Sb_2$ and $LaOCu_{2-\delta}Sb$. The collected PXRD pattern and crystal structure are shown in Fig. 3a and 3b. $LaONi_{2-\delta}Cu_2Sb_2$ and $LaOCu_{2-\delta}Sb$ can be indexed by tetragonal cell with space group P4/nmm (No. 129) and an orthorhombic unit cell with space group Cmma (No. 67), respectively. The refined lattice constants of $LaONi_{2-\delta}Cu_2Sb_2$ and $LaOCu_{2-\delta}Sb$ are $a$=4.2078 (1) Å, $c$=14.8576 (6) Å and $a$=5.8289 (3), $b$=5.7976 (3), $c$=10.2386 (5) Å, respectively. Combined with EDS analysis in Fig. 3c and 3d, we construct the initial models by setting La(1) (-0.25, 0.75, 0.0782),

Ni(1) (-0.25, 0.75, 0.6062), Ni(2) (-0.25, 0.25, 0.5), Cu(1) (-0.25, 0.25, 0.2967), Sb(1) (-0.25, 0.75, 0.4090), Sb(2) (-0.25, 0.75, 0.7976), O(1) (-0.25, 0.25, 0) in $LaONi_{2-\delta}Cu_2Sb_2$, and La(1) (0, 0.25, 0.1245), Cu(1) (0.25, 0, 0.5), Cu(2) (0, 0.25, 0.4070), Sb(1) (0, 0.25, 0.6843), O(1) (0.25, 0, 0) in $LaOCu_{2-\delta}Sb$, respectively. The crystallographic parameters in the above two phases are summarized in Table S1. The refinements converged to $R_p$=1.90 % and 4.12 %, $R_{wp}$=2.82 % and 5.65 %, $R_{expt}$=1.26 % and 3.37 %, $\chi^2$=4.98 and 2.81, respectively, indicating the reliable structural determination. Notably, the lattice constant $b$ of $LaOCu_{2-\delta}Sb$ increases monotonically upon warming from 300-700 K in Fig. S4, while $a$ and $c$ first increase and then suddenly decrease, showing a small kink at 580 K. This anomalous variation in the lattice parameters differs from that observed in $La_2TM_5As_3O_2$ (TM=Cu, Ni), suggesting that the geometry of the structural units plays an important role in determining the properties of this new class of compounds.

Figure 3e presents the structural evolution of $La_2O_2Ni_5Sb_3$ with Cu doping. Above $x$=0.4, the sample undergoes phase separation, forming two new compounds, $LaONi_{2-\delta}Cu_2Sb_2$ and $LaOCu_{2-\delta}Sb$ with different Ni/CuSb units. One can see that all Ni/CuSb units and the fluorite $La_2O_2$ layers stack along the $c$-axis, which shows the typical layered structure characteristics, similar to that of LaOFeAs[30] and $La_2O_2Cu_5As_3$[28].

To relate the properties with structural units, we have carried out the Rietveld refinements for all the PXRD patterns and extracted the structural parameters of $Ni_5Sb_3$, $Ni_{2-\delta}Cu_2Sb_2$, and $Cu_{2-\delta}Sb$, respectively. The left panel of Fig. 4(a) shows the geometry configuration of the $Ni_5Sb_3$ block of $La_2O_2Ni_5Sb_3$, which can be viewed as a standard $Ni_5Sb_3$ block obtained by twisting the length of the NiSb bonds. Here, the As(1)−As(2) distance along the $c$-axis (2.79 Å) locates the bonding regime of As−As covalent bonds. The metallic bond of Ni-Ni exists in the Ni network along the a-axis as indicated by the bond length, 2.62 Å, of Ni(1)-Ni(3). Nevertheless, the Ni(1)-Ni(2) bond length of 2.98 Å nearly exceeds the metallic-bonding range. In the coordination environments of Ni(3) and Ni(2), the Ni(3)-Sb(2), Ni(3)-Sb(1), and short Ni(2)-Sb(1) bond lengths of 2.61 Å, 2.42 Å and 2.20 Å, respectively, suggest covalent bonding character in the $[Ni_5Sb_3]^{2-}$ unit, resembling the Fe-As bonds in $[Fe_2As_2]^{2-}$ layers of iron-based superconductors[30]. The left panel of Fig. 4(b) provides structural detail of the $Ni_{2-\delta}Cu_2Sb_2$ unit of $LaONi_{2-\delta}Cu_2Sb_2$, which can be viewed as two anti-fluorite $Cu_2Sb_2$ layers closely connected by a close-packed Ni-atom layer. Among two $Cu_2Sb_2$ layers, the bond lengths of Cu(1)-Sb(1) and Cu(1)-Sb(2) are 2.69 Å and 2.53 Å, respectively, close to the values in $BaCu_2Sb_2$[31]. The metallic bond length of the Ni(1)-Ni(2) bond in the middle of the Ni layer is 2.63 Å, which is slightly larger than the bond length in Ni metal. On the other hand, the Ni(1)-Cu(1) and Ni(2)-Sb(1) bonds (2.55 Å and 2.50 Å) between the $Cu_2Sb_2$ and Ni layers play a crucial role in stabilizing the $Ni_{2-\delta}Cu_2Sb_2$ unit. The $Cu_{2-\delta}Sb$ unit of $LaOCu_{2-\delta}Sb$ is made up of the loose anti-fluorite $Cu_2Sb_2$ layers with additional embedded Cu atoms, as displayed in the left panel of Fig. 4(c). Here, the bond lengths of Cu(1)-Sb(1) and Cu(2)-Sb(1) are 2.79 Å and 2.84 Å, respectively, slightly larger than the values in $BaCu_2Sb_2$[31].

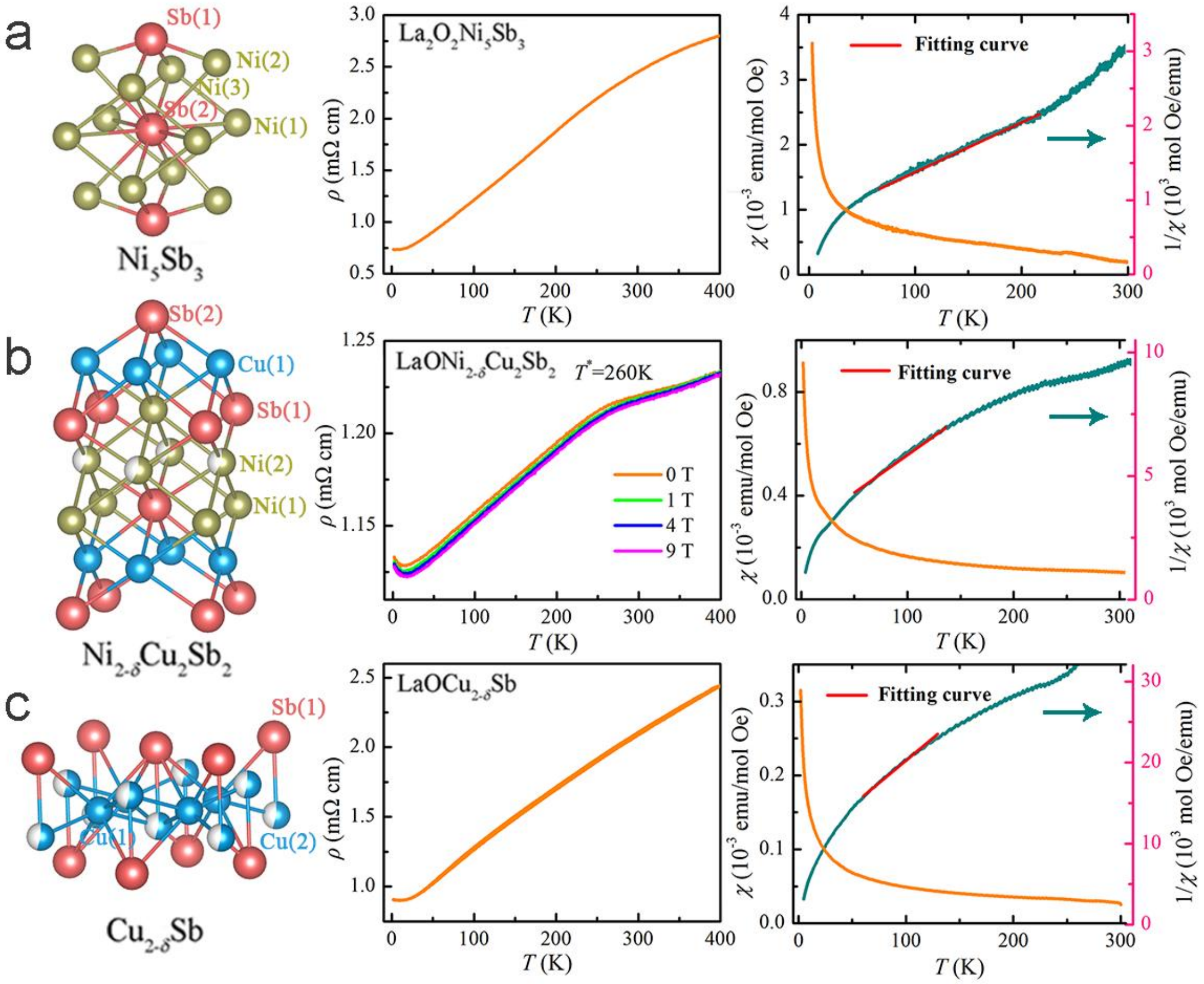

**Fig. 4.** Geometry configuration of Ni/CuSb unit, electrical resistivity as a function of temperature from 1.8-400 K, and temperature-dependent magnetic susceptibility ($\chi$) measured at 1 T field of $La_2O_2Ni_5Sb_3$ (a), $LaONi_{2-\delta}Cu_2Sb_2$ (b), and $LaOCu_{2-\delta}Sb$ (c), respectively.

The middle panel of Fig. 4a-c presents the $\rho-T$ curves of $La_2O_2Ni_5Sb_3$, $LaONi_{2-\delta}Cu_2Sb_2$, and $LaOCu_{2-\delta}Sb$ from 1.8 K to 400 K. The resistivity decreases upon cooling in all three samples, exhibiting metallic behavior. In $LaONi_{2-\delta}Cu_2Sb_2$, a low-temperature resistivity upturn is also observed, possibly associated with vacancy disorder in the Ni layer. Meanwhile, there is a resistivity kink for $LaONi_{2-\delta}Cu_2Sb_2$ at $T^*=260K$, and the external magnetic fields up to 9 T do not weaken this kink. We repeated the electrical transport measurements on $LaONi_{2-\delta}Cu_2Sb_2$. As shown in Fig. S5, the reproduced $\rho-T$ data confirm an anomalous kink around 260 K. The anomaly was reproduced in an independent measurement. Meanwhile, we have detailed the structural evolution with temperature in the $LaONi_{2-\delta}Cu_2Sb_2$, as shown in Fig. S6(a). Upon cooling, both lattice constants $a$ and $c$ decrease monotonically in Fig. S6(b), demonstrating no structural phase transition in $LaONi_{2-\delta}Cu_2Sb_2$ from 10-300 K. Furthermore, low-temperature electron-diffraction measurements reveal no detectable CDW-associated satellite spots under the measured conditions, as shown in Fig. S7. Combined with the $\rho-T$ curve and temperature-dependent XRD results, we suggest that this kink is not accompanied by a detectable structural transition in XRD or a CDW-associated diffraction signature in electron diffraction, but may be related to a spin-density wave or another type of hidden order.

In three samples, the $1/\chi$-$T$ data were fitted using the Curie–Weiss expression $\chi=C/(T-\theta)$, equivalently $1/\chi=(T-\theta)/C$, see the right panel of Fig. 4a-c. The resultant $\mu_{eff}$ and $\theta$ are 0.45 $\mu_B$ /Ni and -98 K of $La_2O_2Ni_5Sb_3$, 0.35 $\mu_B$ /Ni and -86 K of $LaONi_{2-\delta}Cu_2Sb_2$, and 0.17 $\mu_B$/Cu and -72 K of $LaOCu_{2-\delta}Sb$, respectively. These results suggest that the magnetic moments are not fully localized in these Ni- or Cu-based compounds and that antiferromagnetic interactions are present.

The structural evolution from $La_2O_2Ni_5Sb_3$ to $LaONi_{2-\delta}Cu_2Sb_2$ and $LaOCu_{2-\delta}Sb$ with Cu doping highlights the rich chemistry and tunability of this layered nickelate family. The structural transition temperature of $La_2O_2Ni_5Sb_3$ may lie above 825 K, which highlights the sensitivity of the lattice geometry and crystal symmetry to pnictogen substitution. Beyond $x=0.4$, the $La_2O_2(Ni_{1-x}Cu_x)_5Sb_3$ undergoes a phase separation, yielding two distinct layered structures. The geometry of the constituent [Ni/Cu-Sb] blocks evolves significantly: from the twisted $Ni_5Sb_3$ block in the parent compound, to two closely connected anti-fluorite $Ni/Cu_2Sb_2$ layers sandwiching a Ni layer in $LaONi_{2-\delta}Cu_2Sb_2$, and finally to a looser anti-fluorite $Cu_2Sb_2$ layer with embedded Cu atoms in $LaOCu_{2-\delta}Sb$. The bond lengths summarized above provide a concrete structural basis for this evolution. In $La_2O_2Ni_5Sb_3$, the Ni(1)-Ni(3) contact of 2.62 Å, together with the short Ni-Sb bonds of 2.20-2.61 Å, reflects the mixed metallic and covalent bonding within the $Ni_5Sb_3$ block. In $LaONi_{2-\delta}Cu_2Sb_2$, the two anti-fluorite $Cu_2Sb_2$ layers are connected through the intervening Ni layer, with Ni(1)-Cu(1) and Ni(2)-Sb(1) bonds of 2.55 and 2.50 Å between these layers. The subsequent formation of $LaOCu_{2-\delta}Sb$ produces a looser $Cu_{2-\delta}Sb$ framework with additional embedded Cu atoms. These comparisons show that Cu substitution is accompanied by substantial changes in local coordination, bonding distances, and the connectivity of the conducting blocks. The observed phase evolution can therefore be discussed primarily in terms of the chemical tailoring of these layered structural units rather than the nominal Ni valence alone.

Average formal Ni valence of approximately +2.5 in $La_3Ni_2O_{7-\delta}$, surpassing a nominal Ni valence of $+(1+\delta)$ observed in $LaNiO_2$ thin-film superconductors, challenges the conventional $3d^{9-\delta}$ rule established from cuprate superconductors. The different nominal Ni valences and electronic configurations of infinite-layer nickelates and $La_3Ni_2O_7$ illustrate that nickelate superconductivity is not restricted to the cuprate-like nominal $3d^9$ configuration. However, in the XPS spectra of $La_2O_2(Ni_{1-x}Cu_x)_5Sb_3$ (x = 0 and 0.4) in Fig. S8, the binding-energy position of the most prominent Ni $2p_{3/2}$ peak essentially coincides with that of the $La^{3+}$ $3d_{3/2}$ core-level peak, resulting in a strong overlap between the two features. Consequently, the Ni $2p_{3/2}$ component cannot be reliably identified or deconvoluted, preventing a reliable determination of the actual Ni valence state from this peak. Based solely on nominal composition and charge neutrality, with the assumption that Cu is +1, Sb is -3, La is +3 and O is -2, we estimate a nominal average Ni valence ranging from +1.40 to approximately +1.67 within the $La_2O_2(Ni_{1-x}Cu_x)_5Sb_3$ solid solution ($x<0.4$). These charge-neutrality estimates illustrate the composition dependence of the nominal charge balance, but do not establish experimentally tunable Ni oxidation states or a continuous electronic regime.

The metallic resistivity behavior observed in all three compounds confirms their conductive nature. However, the resistivity kink at $T^* \approx 260$ K in $LaONi_{2-\delta}Cu_2Sb_2$, which is insensitive to magnetic field, is intriguing. Combined with the absence of a detectable structural change in the temperature-dependent XRD data and of CDW-associated satellite spots in the low-temperature electron-diffraction data, respectively, this feature may point toward a possible spin-density wave or another type of hidden order within the $Ni/Cu_2Sb_2$ block. The Curie-Weiss behavior of the magnetic susceptibility, with small effective moments and negative Weiss temperatures, indicates the presence of weak, itinerant antiferromagnetic correlations in these compounds. The discovery of these new phases expands the material base for exploring high-pressure phenomena. The layered nature, chemical tunability, and presence of mixed bonding suggest that these compounds merit further investigation of their electronic structures. It remains to be investigated whether external perturbations including high pressure and substrate strain can induce superconductivity in these materials.

## Conclusion

In conclusion, we have successfully discovered and synthesized a series of novel layered compounds, $La_2O_2Ni_5Sb_3$ (Immm), $LaONi_{2-\delta}Cu_2Sb_2$ (P4/nmm), and $LaOCu_{2-\delta}Sb$ (Cmma), through Sb and Cu substitution in the $La_2O_2(Ni_{1-x}Cu_x)_5As_3$ system. The Sb substitution in $La_2O_2Ni_5As_3$ successfully stabilizes the orthorhombic Immm structure at room temperature. Further increasing the Cu content triggers a phase separation, leading to the discovery of a novel copper-containing layered compound $LaOCu_{2-\delta}Sb$ and a hybrid $LaONi_{2-\delta}Cu_2Sb_2$ compound. Detailed structural analyses reveal the evolution of the [Ni/Cu-Sb] building blocks and their mixed metallic-covalent bonding nature. All compounds exhibit metallic conduction and weak itinerant antiferromagnetic correlations at ambient pressure. Notably, $LaONi_{2-\delta}Cu_2Sb_2$ shows an anomalous resistivity kink near 260 K, hinting at a possible spin-density-wave or other hidden order. This work significantly enriches the family of nickel-based layered materials and provides new candidate systems for investigating the relationship between structure, electronic correlations, and potential superconductivity.

**Acknowledgments:** This project is supported by the National Natural Science Foundation of China (NSFC) (Grant No. 52572293), National Key Research and Development Program of China (Nos. 2021YFA1401800, 2023YFA1406301) This work was supported by the Synergetic Extreme Condition User Facility (SECUF, https://cstr.cn/31123.02.SECUF)，including the sample preselection and characterization station.